# Electron scattering cross sections from acetonitrile ($CH_3CN$)

Ana I. Lozano[1,2], Francisco Blanco[3], Juan C. Oller[4], Paulo Limão-Vieira[5], and Gustavo García[1,a)]

[1] *Instituto de Física Fundamental, Consejo Superior de Investigaciones Científicas, Serrano 113- bis, 28006 Madrid, Spain*

[2] *Université Toulouse, CNRS, LCAR, F-31062, Toulouse, France*

[3] *Departamento de Estructura de la Materia, Física Térmica y Electrónica eIPARCOS, Universidad Complutense de Madrid, 28040 Madrid, Spain*

[4] *División de Tecnología e Investigación Científica, Centro de Investigaciones Energéticas, Medioambientales y Tecnológicas, 28040 Madrid, Spain*

[5] *Atomic and Molecular Collisions Laboratory, CEFITEC, Department of Physics, Universidade NOVA de Lisboa, 2829-516 Caparica, Portugal*

[a)] Electronic mail: g.garcia@csic.es, ggtejedor@gmail.com

## ABSTRACT

Total electron scattering cross sections for acetonitrile ($CH_3CN$) have been measured for impact energies from 1.4 to 80 eV with a magnetically confined electron transmission beam apparatus, with random uncertainties within 5%. To our knowledge, these are the first experimental total cross sections reported for this molecule. Differential and integral elastic, electronic excitation and ionization cross sections have been calculated using the independent atom model with screening-corrected additivity rule and interference effects (IAM-SCAR+I). In addition, rotational excitation cross sections have been calculated using the first Born approximation. Excluding rotational excitation, which is not resolved in the transmission experiment, measured and calculated total cross sections agree within the combined uncertainties at intermediate energies. The comparison with available elastic differential cross section data shows that rotational excitation dominates at small scattering angles and low energies, which complicates the assessment of low-energy integral elastic cross sections. Several resonant structures observed below 20 eV have been isolated from the total cross section, providing absolute electron attachment cross sections for the first time. The most intense one, centered at 2.8 eV, is assigned to the $\pi^*$ shape resonance and shows structure attributable to nuclear motion in the temporary anion. Comparison with absolute dissociative electron attachment data suggests that, below 10 eV, the majority of the attachment events result in autodetachment.

# I. INTRODUCTION

Acetonitrile ($CH_3CN$) is among the most abundant and widespread nitrogen-containing organic compounds in the universe. It has been identified in Titan's atmosphere, cometary comae, and the interstellar medium[1]. Understanding its electron-driven chemistry is thus crucial for simulating the chemical evolution of these environments. It belongs to the family of nitrile molecules that played a central role in the chemical processes that may have led to the emergence of life.[2] Electron irradiation of acetonitrile ices at low temperatures, mimicking conditions in space, leads to the formation of new molecular species. These processes are governed by the same fundamental electron-molecule interactions described by scattering cross sections. In addition, accurate cross section data for molecules like acetonitrile are needed to model plasma discharge composition, optimize plasma-enhanced chemical vapor deposition processes, and understand reactive ion etching environments used in microelectronics manufacturing[3]. Low energy electron interactions with biological molecules play an important role in radiation damage[4]. Acetonitrile, while not a biomolecule itself, serves as a model system for understanding electron interactions with polar, nitrogen-containing organic molecules. It has also been considered as a nitrile precursor candidate for the controlled deposition of nitrogen-containing functional layers at the nanoscale, and the cross sections governing their electron-induced decomposition must be characterized[5].

Apart from the aforementioned applications, electron scattering from acetonitrile is of fundamental interest as a reference system for computational methods. Differential and integral elastic scattering cross sections from $CH_3CN$ have been recently studied using both theoretical[6,7,8] and experimental[9] approaches. In particular, the $\pi^*$ shape resonance near 2–3 eV in acetonitrile provides a stringent test for R-matrix[10] and Schwinger multichannel (SMC)[11] theoretical approaches, making it a valuable molecular target for benchmarking quantum scattering calculations. In addition, acetonitrile possesses a considerable dipole moment (3.91 D[12]) which introduces serious complications to properly analyze theoretical and experimental electron scattering cross section data[13]. To our knowledge, no earlier experimental total electron scattering cross sections have been published.

This article presents total electron scattering cross sections (TCS) for impact energies between 1.4 and 80 eV as measured in a magnetically confined transmission beam apparatus[14] with experimental random uncertainties within 5%. Electron attachment (EAt) resonances have been identified as local TCS maxima in the lower energy region (0-20 eV) and their corresponding absolute EAt cross sections have been extracted from the TCS values through a self-consistent scattering channel deconvolution process. We have also used our independent atom with screening corrected additivity rule method (IAM-SCAR)[15] including interference effects (IAM-SCAR+I)[16] to calculate differential and integral elastic along with integral electronic excitation and ionization cross sections. This method has proven to be accurate, to within 10%, for energies above 10–20 eV[17]. In addition, rotational excitation cross sections have been calculated using the Born approximation[17]. The remainder of this article is organized as follows: the theoretical and experimental methods utilized to derive the present cross sections are summarized in Section II. In Section III, these results are discussed and compared with previous measurements and calculations available in the literature. Finally, we draw some conclusions in Section IV.

# II. METHODS

## A. Experiment

The experimental configuration and methodology utilized in this research have been thoroughly detailed in earlier publications (see Lozano et al.[18] and references therein) and only a brief overview will be provided here.

The whole apparatus is enveloped by a strong (0.1 T) axial magnetic field that confines and directs the electron beam throughout its various chambers. In summary, the main beam is produced by thermionic emission from a hairpin filament with an initial energy spread of approximately 500 meV. It is then injected into a nitrogen gas trap, where electrons are held for approximately 50 ms by using a pulsed electric potential barrier at either end of this chamber. Throughout this period, the main electron beam is cooled down by successive collisions with nitrogen molecules within the chamber. Through this process, as detailed by Lozano et al.[18], the initial energy dispersion of the electron beam is decreased to approximately 100 meV. The electron beam is then moved to the scattering chamber, where the target molecule is introduced through a leak valve. The gas pressure within this chamber is maintained at a constant level and recorded using a Baratron capacitance manometer. Transmitted electrons undergo energy analysis using a retarding potential analyzer (RPA) and are ultimately detected by a double microchannel plate (MCP) electron multiplier functioning in single counting mode. To prevent pulse pile-up, the counting rate has been maintained below $10^3$ Hz (equivalent to a current of $10^{-16}$ A). By selecting the operating point as specified in Lozano et al.[18], the energy resolution can be significantly enhanced, reaching around 50 meV. Measurement parameters, along with data collection and evaluation, are managed by custom designed LabView (National Instruments) software. The total electron scattering cross sections are obtained for each energy by using the well-known Beer-Lambert attenuation law and assuming an ideal gas behavior. Additionally, to avoid multiple scattering processes and ensure the validity of the Beer-Lambert law, a convenient range of gas pressures (0.1-2 mTorr) is determined and maintained during the attenuation measurements. The temperature inside the scattering chamber has been maintained in the range of 35-40 °C, near the operating temperature of the MKS Baratron gauge. To reduce statistical uncertainties to about 4%, at least five attenuation curves were recorded for every impact energy. Taking into account all the recognized random error contributions (see Lozano et al.[18] for details) an overall uncertainty limit of ± 5% is achieved for the current measurements. The total uncertainty (±5%) attributed to the absolute TCS values is derived by combining in quadrature the statistical uncertainties (4%), absolute pressure and temperature determination (1%), and fitting procedures (1%).

A significant constraint on the precision of transmission-beam experiments is the detector's acceptance angle (angular resolution). Electrons that are elastically or rotationally scattered into this angle are not recognized as scattered electrons by the detector (“missing angle” effect[18]), leading to a decreased measured TCS value. In this experimental arrangement the angular resolution ($\Delta\theta$) is related to the energy resolution ($\Delta E$) and the incident electron energy ($E$) because of the magnetic confinement, as described by the equation below:

$$\Delta\theta = \arccos\left[\sqrt{1 - (\frac{\Delta E}{E})}\right] , \tag{1}$$

where the “missing angle” ($\Delta\theta$) contribution increases for decreasing energies (see Lozano et al.[18] for details). In the case of highly polar molecules, such as acetonitrile, the main contribution to this systematic error comes from the electrons scattered into the detector’s acceptance angle after leaving the target molecule in a rotationally excited state. Since the rotational excitation differential cross sections are strongly peaked in the forward direction and the average excitation energy of acetonitrile at 300 K is about 1.8 meV, current electron transmission systems are not able to resolve these processes. As described below, $\Delta\theta$ can be estimated by means of calculated differential elastic and rotational excitation cross sections.

## B. Calculations

Differential and integral elastic cross sections along with integral inelastic, electronic excitation, and ionization cross sections have been obtained using our IAM-SCAR+I technique. The method of calculation has been thoroughly detailed in earlier publications[15-17]. In summary, the molecular target is considered as an aggregate of its constituent atoms, with each atom depicted by an ab initio optical potential. The real part of the potential accounts for elastic scattering, while the imaginary part, also known as the “absorption potential” represents the inelastic processes. The differential scattering cross sections (DCS) are obtained from the atomic data by the screening corrected additivity rule (SCAR) approach, incorporating interference (I) corrections by summing all the atomic amplitudes, along with the phase coefficients. Subsequently, by integrating over all the scattered angular range, the integral scattering cross sections (ICS) are obtained. It is a fixed-nuclei representation; thus vibrational and rotational excitations are excluded from this calculation. Nonetheless, as previously stated, acetonitrile possesses a notable permanent dipole moment, making rotational excitations important in its electron scattering profile, particularly at lower energies. We have subsequently performed an independent calculation of differential and integral rotational excitation cross sections utilizing the Born approximation[17].

Finally, our calculated TCS is obtained by summing up the elastic, rotational excitation, electronic excitation and ionization cross sections. This calculation procedure has been applied to a great number of molecular targets from diatomic to polyatomic molecules (see Lozano et al.[19] and references therein). The uncertainties assigned to the current calculated data have been derived from comparisons with accurate experimental values across various molecular configurations. We can then safely assign to the present elastic, electronic excitation, ionization and total electron scattering cross sections an overall uncertainty limit of ±10% for electron impact energies higher than 15 eV. Below this limit, the present calculation should be considered merely indicative.

As aforementioned, we have estimated the contribution of the missing angles to the measured cross sections ($\sigma(\Delta\theta)$) by integrating the differential elastic and rotational cross sections ($d(\sigma_{el} + \sigma_{rot})/d\Omega$), calculated with the above procedure, over the detector’s acceptance angle ($\Delta\theta$), following the expression:

$$\sigma(\Delta\theta) = 2\pi \left(\int_{0}^{\Delta\theta} \frac{d(\sigma_{el}+\sigma_{rot})}{d\Omega} \sin\theta d\theta + \int_{180-\Delta\theta}^{180} \frac{d(\sigma_{el}+\sigma_{rot})}{d\Omega} \sin\theta d\theta\right), \quad (2)$$

The second integral accounts for electrons elastically and rotationally scattered close to 180°. These electrons are reflected back by the potential barrier at the entrance of the scattering region, travel again through the gas cell and reach the detector within its acceptance angle. They are therefore indistinguishable from unscattered electrons (see Ref. 18). Because the DCS is considerably smaller at backward angles, this term contributes far less to $\sigma(\Delta\theta)$ than does the first integral.

# III. RESULTS AND DISCUSSION

## A. Total electron scattering cross section

The present experimental TCS values for impact energies between 1.4 and 80 eV are plotted in Figure 1 and listed in Table I. As previously noted, no experimental data for comparison have been found in the literature. The TCS we calculated using the IAM-SCAR+I method is also shown in this figure for comparison. Nonetheless, it is crucial to first address the significance of the permanent dipole moment that acetonitrile has in relation to this discussion. When the incident electron interacts with the polar target molecule there is a high probability of inducing rotational excitations by transferring a portion of its kinetic energy and suffering a trajectory deflection. As aforementioned we calculated the differential and integral rotational excitation cross sections for a free electric dipole in the framework of the first Born approximation[17]. Integral values remarkably increase for the lower energies while the differential ones are strongly peaked in the forward direction. In addition, the average excitation energy of $CH_3CN$ at 300 K is 1.8 meV, thus rotational excitation processes are excluded from the current TCS results. More precisely, rotational excitation cannot be distinguished energetically, and rotationally scattered electrons are only discriminated by angle. According to our Born calculation, about 70 % of the rotational excitation cross section corresponds to deflections smaller than the acceptance angle $\Delta\theta$ and is therefore not detected, while the remaining 30 % contributes to the measured TCS. This is why the strong low-energy increase expected from the large dipole moment is not observed in the present data. The missing-angle corrections in Table I, given separately, only accounts for the elastic scattering contribution but the magnitude of this effect can be estimated from the current TCS calculation in Figure 1 by comparing results with and without rotational excitation. Figure 1 illustrates good agreement between our experimental and theoretical data for impact energies above 20 eV when rotational excitations are not included in the IAM-SCAR+I calculation. Below 20 eV our calculation method does not incorporate the molecular structure of the target, yielding only a qualitative representation of the cross sections. Numerical values of the present experimental and theoretical results are displayed in Table I, including the energy and angular resolution along with an estimation of the systematic error from electrons elastically scattered into the acceptance angle of the detector (missing angle correction). All these data exclude rotational excitations.

TABLE I. Present experimental total electron scattering cross sections (TCS) for $CH_3CN$, with their uncertainties and energy resolution ($\Delta$E), and present IAM-SCAR+I calculated TCS (excluding rotational excitation), together with the detector acceptance angle and the estimated missing-angle correction due to the elastic scattering (this correction is not included in the current experimental TCS results). Cross sections are given in units of $10^{-20}$ $m^2$.

| **Energy (eV)** | **Experimental** | | | **Calculation** | | |
| --- | --- | --- | --- | --- | --- | --- |
| | **TCS ($10^{-20}m^2$)** | **Uncertainty ($10^{-20}m^2$)** | **$\Delta$E (eV)** | **TCS ($10^{-20}m^2$)** | **Acceptance angle (deg)** | **Correction ($10^{-20}m^2$)** |
| 1.4 | 35.8 | 1.3 | 0.08 | 51.6 | 13.3 | 1.6 |
| 1.6 | 35.2 | 1 | 0.08 | | | |
| 1.8 | 34.3 | 0.9 | 0.08 | | | |
| 2.0 | 31.9 | 1.4 | 0.08 | 48.2 | 11.5 | 0.85 |
| 2.1 | 31.2 | 0.4 | 0.08 | | | |
| 2.2 | 31.2 | 1 | 0.08 | | | |
| 2.3 | 33.0 | 1.4 | 0.08 | | | |
| 2.4 | 36.3 | 1.5 | 0.08 | | | |
| 2.5 | 39.8 | 1.1 | 0.08 | | | |
| 2.6 | 43.7 | 1.2 | 0.08 | | | |
| 2.7 | 41.9 | 1.3 | 0.08 | | | |
| 2.8 | 44.2 | 1.4 | 0.08 | | | |
| 2.9 | 42.6 | 2.1 | 0.08 | | | |
| 3.0 | 43.4 | 2.2 | 0.08 | 41.4 | 9.4 | 0.82 |
| 3.1 | 42.6 | 1.5 | 0.08 | | | |
| 3.2 | 42.6 | 0.8 | 0.08 | | | |
| 3.3 | 41.5 | 1.5 | 0.08 | | | |
| 3.4 | 38.7 | 1.5 | 0.08 | | | |
| 3.5 | 37.4 | 0.6 | 0.08 | | | |
| 3.6 | 34.8 | 1.1 | 0.08 | | | |
| 3.7 | 36.2 | 0.3 | 0.08 | | | |
| 3.8 | 36.0 | 0.4 | 0.08 | | | |
| 3.9 | 34.3 | 0.3 | 0.08 | | | |
| 4.0 | 32.4 | 1.4 | 0.08 | 38.1 | 8.1 | 0.21 |
| 4.2 | 32.7 | 1.8 | 0.08 | | | |
| 4.4 | 32.6 | 1.1 | 0.08 | | | |
| 4.6 | 32.7 | 1.5 | 0.08 | | | |
| 4.8 | 33.0 | 0.6 | 0.08 | | | |
| 5.0 | 31.3 | 0.3 | 0.08 | 36.7 | 7.3 | 0.42 |
| 5.2 | 31.6 | 1.0 | 0.08 | | | |
| 5.3 | 33.7 | 1.2 | 0.08 | | | |
| 5.4 | 34.8 | 1.2 | 0.08 | | | |
| 5.6 | 33.9 | 0.8 | 0.08 | | | |
| 5.8 | 31.8 | 0.7 | 0.08 | | | |
| 6.0 | 32.5 | 0.8 | 0.08 | | | |
| 6.2 | 32.7 | 1.1 | 0.08 | | | |
| 6.4 | 33.3 | 0.7 | 0.08 | | | |
| 6.6 | 34.1 | 1.0 | 0.08 | | | |
| 6.8 | 33.4 | 1.0 | 0.08 | | | |
| 7.0 | 35.6 | 1.4 | 0.08 | 34.2 | 6.1 | 0.58 |
| 7.2 | 36.3 | 1.5 | 0.08 | | | |
| 7.4 | 35.5 | 0.5 | 0.08 | | | |
| 7.6 | 35.6 | 0.9 | 0.08 | | | |
| 7.8 | 36.2 | 1.8 | 0.08 | | | |
| 8 | 34.6 | 1.1 | 0.08 | | | |
| 8.2 | 34.9 | 0.8 | 0.08 | | | |
| 8.5 | 36.7 | 0.8 | 0.08 | | | |
| 8.8 | 37.0 | 1.7 | 0.08 | | | |
| 9 | 36.5 | 1.4 | 0.08 | | | |
| 9.2 | 34.9 | 1.1 | 0.08 | | | |
| 9.5 | 35.6 | 0.8 | 0.08 | | | |
| 9.8 | 35.8 | 1.2 | 0.08 | | | |
| 10 | 32.9 | 0.6 | 0.1 | 31.7 | 5.7 | 0.56 |
| 10.3 | 34.1 | 0.8 | 0.1 | | | |
| 10.5 | 36.0 | 0.8 | 0.1 | | | |
| 11 | 35.0 | 0.6 | 0.1 | | | |
| 11.3 | 35.3 | 1.7 | 0.1 | | | |
| 11.5 | 39.2 | 1.7 | 0.1 | | | |
| 11.8 | 38.1 | 1.5 | 0.1 | | | |
| 12 | 36.2 | 1.4 | 0.1 | | | |
| 12.5 | 35.6 | 1.2 | 0.1 | | | |
| 13 | 36.2 | 0.4 | 0.1 | | | |
| 13.5 | 37.4 | 2 | 0.1 | | | |
| 14 | 34.0 | 1.8 | 0.1 | | | |
| 15 | 35.4 | 1.3 | 0.1 | 30.0 | 4.7 | 0.58 |
| 16 | 35.0 | 1.5 | 0.1 | | | |
| 17 | 32.2 | 1.6 | 0.1 | | | |
| 18 | 32.7 | 0.6 | 0.1 | | | |
| 19 | 31 | 0.8 | 0.1 | | | |
| 20 | 30 | 0.5 | 0.1 | 29.1 | 4.0 | 0.11 |
| 22 | 29.8 | 1.3 | 0.1 | | | |
| 25 | 29.3 | 0.8 | 0.1 | | | |
| 30 | 28.4 | 0.6 | 0.15 | 27.5 | 4.0 | 0.13 |
| 35 | 28.1 | 0.7 | 0.15 | | | |
| 40 | 27.3 | 0.7 | 0.15 | 25.6 | 3.5 | 0.16 |
| 45 | 26.7 | 0.3 | 0.15 | | | |
| 50 | 24.4 | 0.5 | 0.15 | 23.9 | 3.1 | 0.17 |
| 55 | 23.5 | 0.8 | 0.15 | | | |
| 60 | 22.7 | 0.9 | 0.15 | | | |
| 70 | 21.4 | 0.7 | 0.15 | 21.3 | 2.6 | 0.20 |
| 80 | 19.0 | 0.5 | 0.15 | | | |

The large dipole moment of $CH_3CN$ (3.92 D) exceeds the empirical critical value (~2.5 D) for binding an electron in a dipole-bound state (DBS). Rydberg electron transfer experiments[20] and high-level calculations[21,22] give a DBS binding energy of 11.5–18 meV. Being a bound state, the DBS is not accessible in the present transmission experiment. Its possible signature in scattering, vibrational Feshbach resonances just below the vibrational excitation thresholds (< 0.4 eV), lies below our lowest measured energy and is much narrower than our energy resolution.

## B. Elastic and rotational excitation cross section

Elastic scattering processes are those in which only kinetic energy is transferred between the projectile and the target, meaning that no internal molecular degrees of freedom are excited. Clearly, this condition must be verified after the collision time and at distances exceeding the interaction potential range. With regard to differential elastic cross sections, the angular distribution of scattered electrons is mostly focused in the forward direction at higher energies, while it seems more isotropic at lower energies. Concerning rotational excitations, even though they are inelastic events, the associated excitation energies are quite low, usually below the limits of experimental energy resolution, and the resulting angular distribution of scattered electrons is sharply concentrated in the forward direction. These features of the elastic and rotational excitation collisions complicate the comparison of theoretical and experimental results, requiring an additional analysis of the particular conditions of the employed techniques. To illustrate this point, we have included in Figure 1 the integral elastic and rotational excitation cross section calculated by different authors. Within our IAM-SCAR+I approach, atom positions are fixed; the permanent dipole moment of the molecule, in contrast to the molecular polarizability, is not included in the scattering equation, making the resulting integral elastic cross section (IECS) unaffected by rotational excitation. As already mentioned, we obtained the rotational excitation cross section via a separate calculation using the Born approximation. This situation differs from the other methods shown in the figure (Schwinger procedures and R-matrix) where, despite also assuming a frozen atom scheme, the permanent dipole moment intervenes in the scattering equation, resulting in a singularity in the forward elastic scattering amplitude. To avoid this problem and also include the long-range interaction of the dipole potential beyond the maximum partial wave affordable for the scattering equation used, some approximations have to be implemented. The most common is that called the “Born Closure” by which the total cross section is derived by merging the calculations for the lower partial waves using the corresponding scattering method (Close Coupling, SMC, R-matrix, etc.) with those for the higher partial waves based on the Born approximation, following the additive procedure outlined by Sanna and Gianturco.[23] This process initially solves the problem but introduces some questions, including the proper validity of the Born approximation at such lower energies, which is difficult to verify for highly polar molecules like acetonitrile.

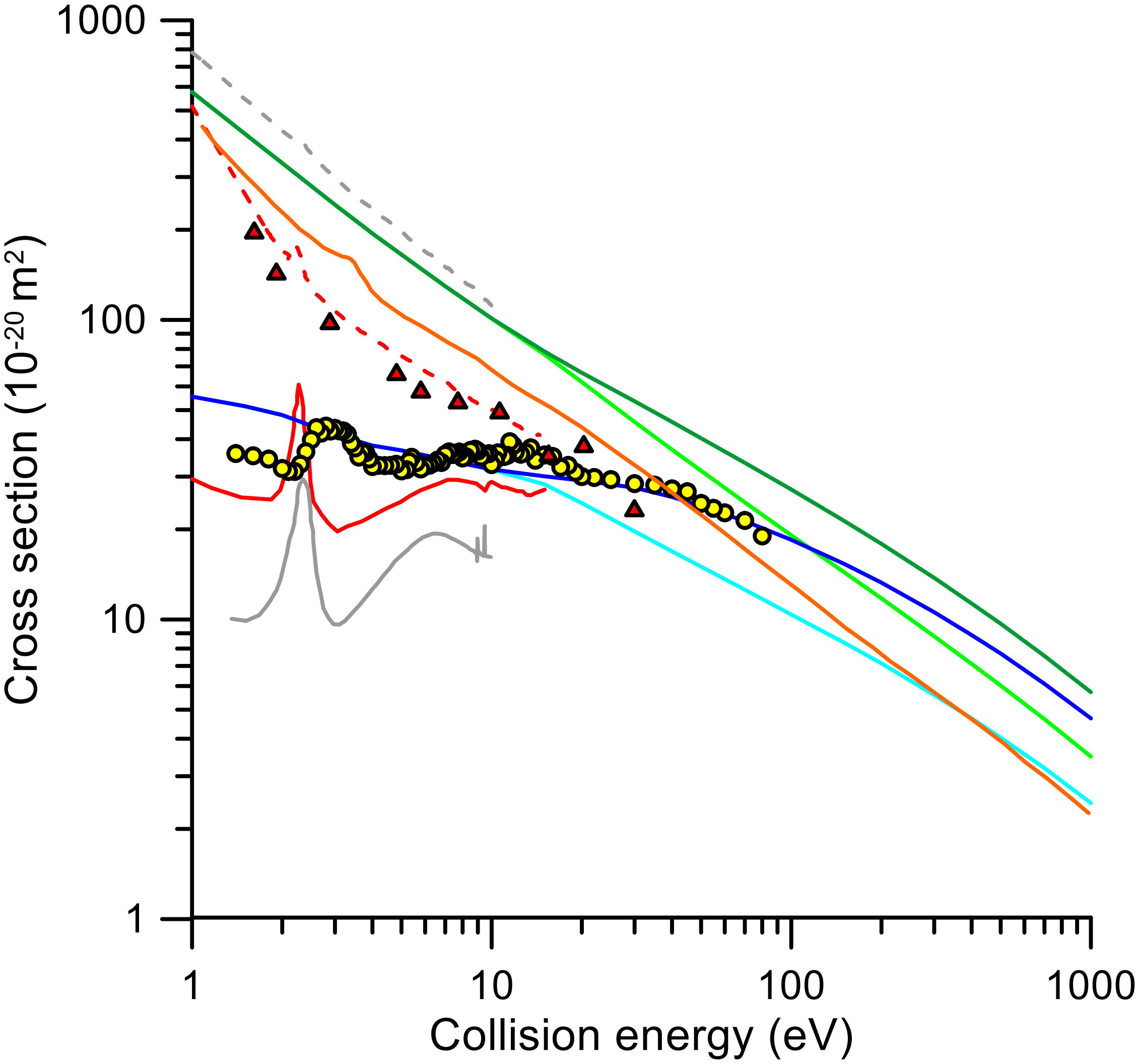

FIG. 1. Total electron scattering from acetonitrile cross sections: present experimental results (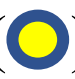) ; present IAM-SCAR+I calculations ( —, excluding rotations, —, adding Born rotational excitations). Integral elastic cross sections: Present IAM-SCAR+I calculation ( — ); Schwinger multichannel calculation from Maioli et al.[6] (— without dipole Born corrections, --- , including Born corrections); R-matrix calculation from Fujimoto et al.[7] ( — , without Born corrections, ---, including Born corrections; Combined ePSE3 code with SCIAM calculation from da Mata et al.[8] (— ); experimental data from Zawadzki and Khakoo[9] ( 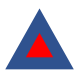 )

Figure 1 shows the integral elastic cross sections with and without Born corrections. A quick examination of this figure reveals that in all cases, the Born corrected IECS are much higher in magnitude than the experimental TCS values, particularly at lower energies where the difference approaches a factor 10. However, the uncorrected IECS of Maioli and Bettega[6], except for the position and magnitude of the resonances noted, are consistent with the present experimental TCS. This result indicates that the discrepancy arises from rotational excitation. The present transmission experiment does not count rotational excitation because it cannot discriminate forward-scattered electrons, not because it cannot discriminate the energy loss. With the retarding potential analyzer set at the operating point $V_0$ (Ref. 18), electrons are rejected only if their longitudinal energy loss exceeds $\Delta E$. The rotational energy transfer (~1.8 meV) is far below $\Delta E$, so rotationally (and elastically) scattered electrons are rejected only when they are deflected beyond the acceptance angle $\Delta\theta$ given by Eq. (1). Since the rotational DCS is strongly peaked forward, most rotational events (about 70 % according to our Born calculation) fall within $\Delta\theta$ and are counted as transmitted. Verifying this point is difficult because of the limited energy resolution of the available electron transmission systems. Examining the behavior of elastic and rotational excitation cross sections at the differential cross section level provides valuable insights into their effect on the TCS. Zawadzki and Khakoo[9] utilized a crossed-beam and relative flow technique to measure the absolute elastic DCS for 0.7-30 eV incident electron energies and 10-130º scattering angles with overall uncertainty limits within 12-18%. This is a well-established method and because of the rigorous procedure and data analysis presented by the authors, we are considering these results as benchmark data for the following comparison between the various theoretical values. First of all, we should note that the specified energy resolution (50 meV) is insufficient to resolve the rotational excitations. This implies that what is presented as elastic DCS actually is elastic+rotational DCS and must be compared with the Born-corrected theoretical results. These experimental results[9] are shown in Figure 2 for incident electron energies of 5, 7, 10, 15, 20, and 30 eV. The differential cross sections we calculated are shown for both scenarios: elastic scattering and elastic+rotational scattering. As shown in this figure, rotational excitations are dominant for the lower scattering angles, especially for the lower energies. In particular, at 5 eV and a scattering angle of 10 degrees the differential elastic+rotational cross section is one order of magnitude higher than the pure elastic. At this energy the agreement between the experimental data[9] and the present calculation is excellent for scattering angles up to 30 degrees. From 40 to 70 degrees, the experimental results present a local minimum which is not replicated by our calculation. However, this behavior is reproduced with varying degrees of success by the calculations derived from the R-matrix and SMC methods of Fujimoto et al.[7] and Maioli and Bettega[6], respectively. The failure of our calculation to reproduce this minimum is expected, since the molecular structure of the target is not included in our calculation. However, for energies above 10 eV, where our IAM-SCAR+I is applicable, our calculation agrees with the experimental results for the entire angular range. The experimental data present a bump solely at 20 eV and for scattering angles ranging from 90 to 110 degrees, which is absent in our calculation. In contrast to expectations, the R-matrix and SMC calculations[7,6] do not agree better with the experiment than ours. This is probably due to the dominance of the dipole interaction which is addressed in all situations under the Born approximation, thereby somewhat obscuring the “ab initio” nature of these techniques. Da Mata et al.[8] reported calculated DCS values through two different methods. One is derived from the ePSE3 code by Gianturco et al.[24], while the other adopts a screening corrected independent atom model (SCIAM) similar to ours. As shown in Figure 2, the first set of data from da Mata et al.[8] tends to align with the experimental results, although it exhibits some unphysical undulations which would require further refinement. The other set of data agrees well with our IAM-SCAR+I result for scattering angles above 35 degrees; however, below this angular limit, values of da Mata et al.[8] are significantly lower than ours, suggesting that their SCIAM method does not incorporate dipole corrections. Nonetheless, regarding the integrated values their IECSs reasonably agree with the Born corrected data from Maioli and Bettega[6], as shown in Figure 1.

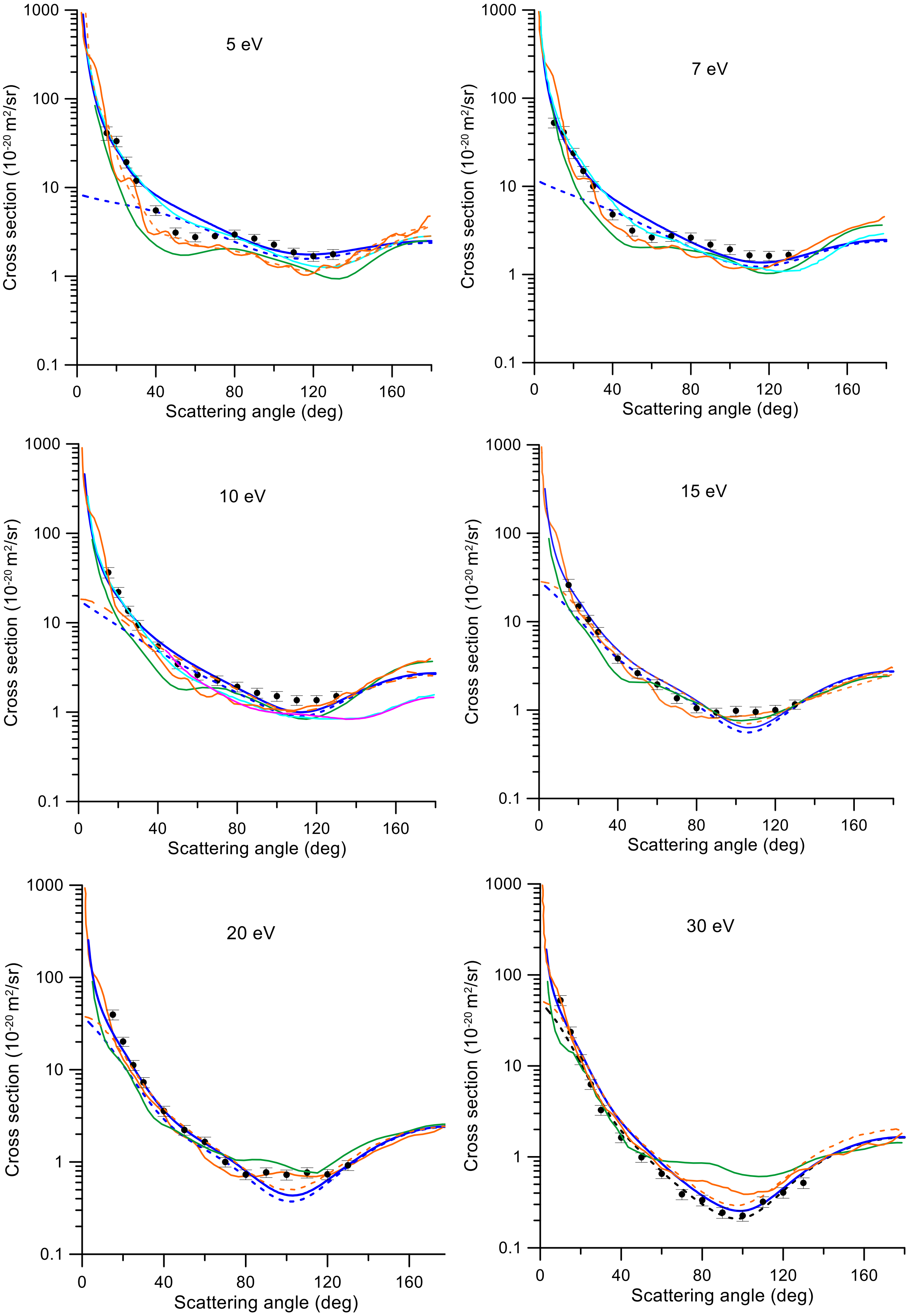

5 eV
Cross section ($10^{-20}$ $m^2$/sr)
1000
100
10
1
0.1
0 40 80 120 160
Scattering angle (deg)

7 eV
Cross section ($10^{-20}$ $m^2$/sr)
1000
100
10
1
0.1
0 40 80 120 160
Scattering angle (deg)

10 eV
Cross section ($10^{-20}$ $m^2$/sr)
1000
100
10
1
0.1
0 40 80 120 160
Scattering angle (deg)

15 eV
Cross section ($10^{-20}$ $m^2$/sr)
1000
100
10
1
0.1
0 40 80 120 160
Scattering angle (deg)

20 eV
Cross section ($10^{-20}$ $m^2$/sr)
1000
100
10
1
0.1
0 40 80 120 160
Scattering angle (deg)

30 eV
Cross section ($10^{-20}$ $m^2$/sr)
1000
100
10
1
0.1
0 40 80 120 160
Scattering angle (deg)

FIG. 2. Elastic and rotational excitation differential cross sections: present IAM-SCAR+I calculations (--- , excluding rotations; — , including dipole Born rotational excitations); Schwinger multichannel calculation, including Born correction, from Maioli and Bettega[6] (—); R-matrix calculation, including Born correction, from Fujimoto et al.[7] ( — ); calculation from da Mata et al.[8], ePSE3 code ( — ), SCIAM method (---); Elastic + rotational excitation measurements from Zawadzki and Khakoo[9] ( ● ).

## C. Electron attachment cross section

For the lower energies, 1-20 eV, some structures are distinguishable in the experimental TCS values. These features can be attributed to the temporary trapping of incident electrons within the molecular potential, resulting in electron attachment (EAt) resonances. The contribution of these processes to the measured TCSs can be obtained by removing the continuum background cross sections from the experimental values, which in this range primarily arise from elastic scattering and electronic excitation, including ionization above 12.2 eV. To achieve this background subtraction, we considered the TCS values adjacent to each resonance or resonance group as the background cross sections. The gaps between these points were smoothly interpolated on a log–log scale. Subsequent to this procedure, the remaining cross sections have been assigned to EAt processes, and the corresponding results are plotted in Figure 3. This figure reveals a prominent structure centered at 2.8 eV, followed by less intense peaks at 4.8, 5.4, 7.8, 8.8, 9.8, 10.5, 11.5, and 13.5 eV. This analysis allowed us to obtain, for the first time, an estimation of the absolute electron attachment cross sections associated with these resonances, as illustrated in Fig. 3.

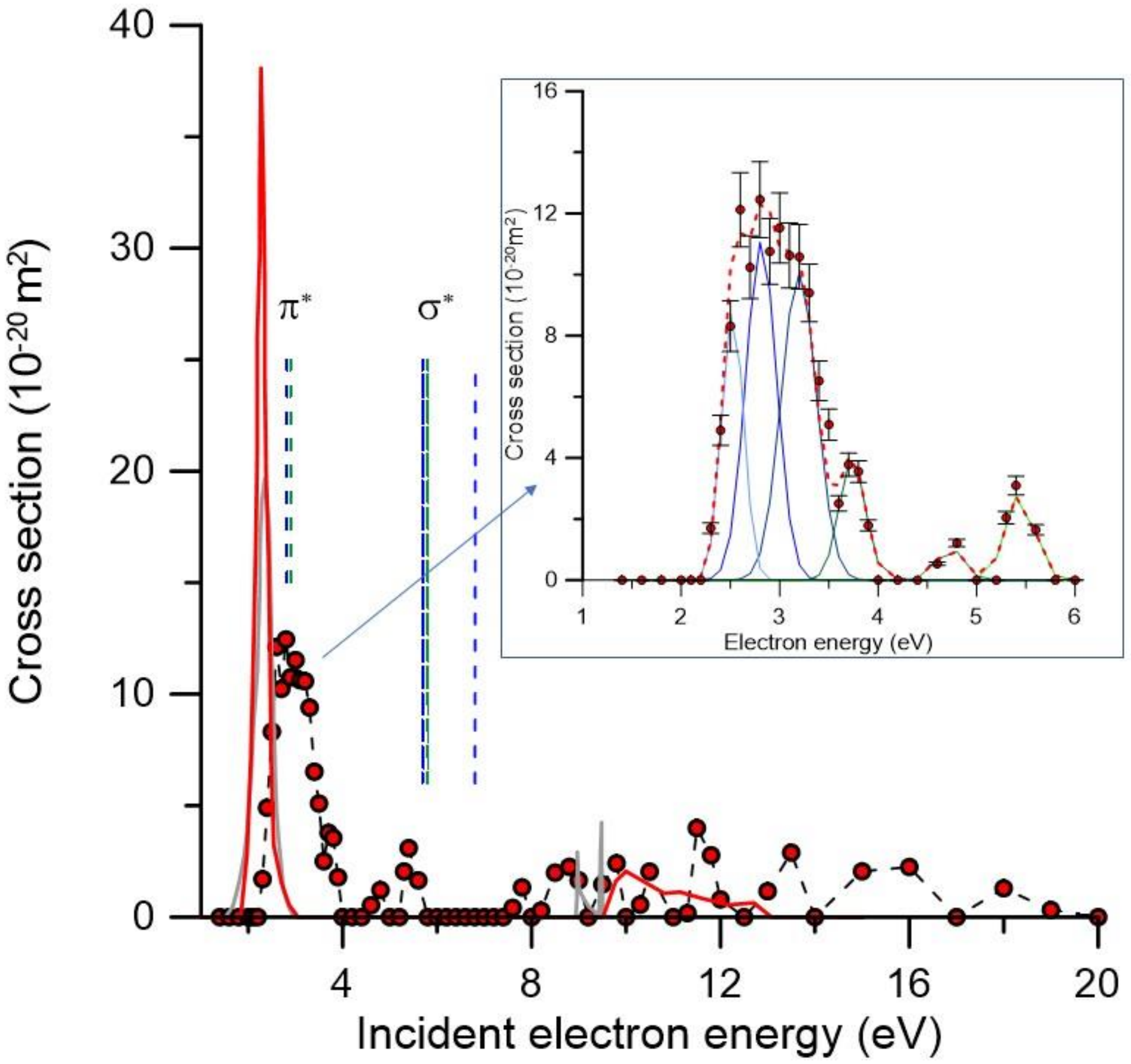

FIG. 3. Electron attachment cross sections: present experimental results (🔴) ; Schwinger multichannel calculation from Maioli and Bettega.[6] (—); R-matrix calculation from Fujimoto et al.[7] ( — ). Inset: detail of the $\pi^*$ resonance area showing its vibrational structure derived from a gaussian deconvolution of the present experimental peak profile.

EAt processes can be directly observed through electron transmission experiments where attached electrons do not exit the target volume, generating resonances in the energy spectra that can be evaluated from the derivative of the transmitted current as a function of the electron energy.[25] Using this technique, Hitchcock et al.[26] determined the attachment energies of three resonances at 2.82, 5.7 and 6.8 eV for electron scattering from acetonitrile, which were tentatively assigned to the $\pi^*$, $\sigma^*_{CH}$ and $\sigma^*_{CC}$ orbitals, respectively (see Ref. 23 for details). As can be seen in Figure 3, the first electron attachment energy agrees very well with that of the prominent resonance we found at 2.8 $\pm$ 0.2 eV. The other two may correspond to the resonances we found at 5.4 and 7.8 eV, respectively, though we must consider that the precision of our subtraction method diminishes with the intensity of the resonances. Taking into account the uncertainties of the cross section involved in this procedure, we estimate that the uncertainties in the positions and intensities of the resulting resonances vary from 10 to 15 %, depending on their relative intensity. Based on this, we can conclude that the current results are consistent with those of Hitchcock et al.[26] in terms of both positions and relative intensities (see ref. 23), staying within the estimated uncertainty limits. A similar behavior was observed by Burrow et al.[27] who found a pronounced resonance at 2.84 eV and a broad one around 6 eV which, based on the energy loss measurements of Edard et al.[28], was assigned as a $\sigma^*$ resonance.

As shown in the previous section, the elastic scattering cross section calculations from Maioli and Bettega[6] and Fujimoto et al.[7] using the SMC and R-matrix methods, respectively, show resonances corresponding to electron attachment processes. Applying a method similar to that mentioned earlier, we can extract the continuum resulting from pure elastic scattering events from the calculated integral elastic cross section to identify their resonant parts. The result of these subtractions is shown in Figure 3. As seen from this figure, the $\pi^*$ resonance derived from the calculations from Maioli and Bettega[6] is located at 2.32 eV, is in reasonable agreement with our experimental result, and was characterized by them as belonging to the $E$ symmetry of $C_{3v}$ group. Maioli and Bettega[6] also mentioned a $\sigma^*$ resonance around 7 eV that we could not identify over their integral elastic continuum but at higher energies around 10-13 eV a broad structure can be derived from their results which may correspond to core excited resonances that we also found at these energies. From the R-matrix calculation of Fujimoto et al.[7] the prominent $\pi^*$ resonance is placed at 2.35 eV, in agreement with the SMC result[6], and other two structures at 6.28 and 8.97 eV. The first one agrees with the above $\sigma^*$ resonance and the latter could be related to these mentioned core excited resonances, although this point is not confirmed in Reference 7 where only the $\pi^*$ resonance is analyzed.

A direct comparison of the shape and magnitude of these calculated resonances with our experimental results is not reasonable. The electron attachment cross sections derived from our experimental results include all possible decay channels after the attachment process (autodetachment with and without vibrational excitation, dissociative electron attachment, neutral dissociation), while the calculated resonances display the temporary electron trapping by the anion potential formed during the collision time. Since no nuclear motion is considered in these calculations, both dissociative processes and autodetachment resulting in vibrational excitation are entirely excluded. Consequently, the calculated resonance width reflects only the electronic autodetachment width, and the calculated profile is narrower and more intense than the one observed in our transmission experiment, where the resonance is broadened by the nuclear dynamics and shows vibrational structure. This is illustrated in the inset of Figure 3, which shows the $\pi^*$ resonance region in detail. A multi-Gaussian fit using a commercial program (MagicPlot) shows three structures at approximately 2.5, 2.8 and 3.2 eV, with the central one being the most prominent. Their spacing, of about 0.3–0.4 eV, suggests that the vibrational motion of the temporary anion along the nuclear coordinates significantly influenced by the occupancy of the $\pi^*$ orbital, particularly the C≡N stretching, governs the shape of the resonance. A detailed assignment would require a treatment of the nuclear dynamics beyond fixed-nuclei calculations. Nonetheless, the agreement in the resonance positions provides a measure of the ability of the different theoretical approaches to reproduce the experimental observations.

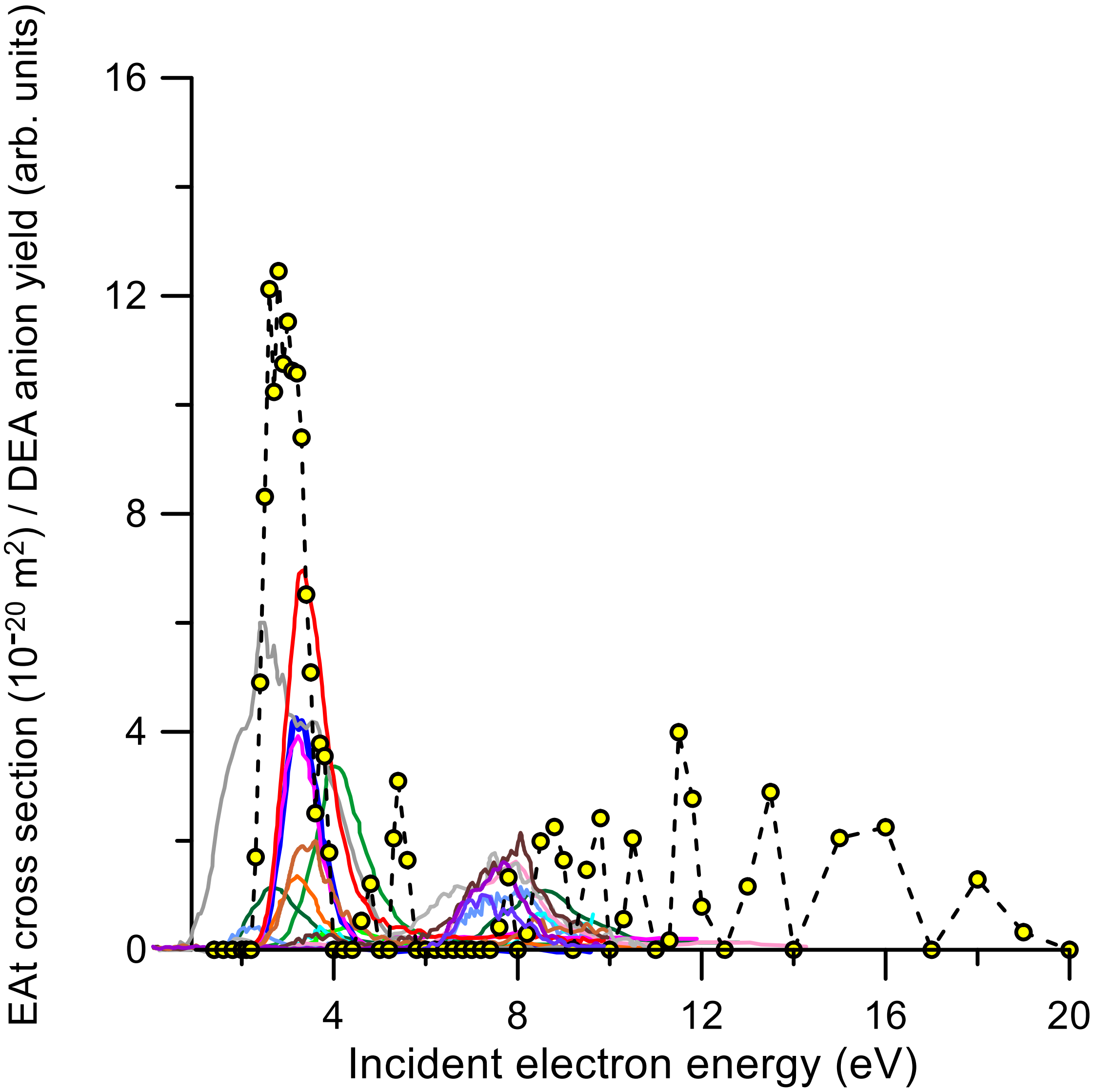

FIG. 4. Experimental relative DEA cross sections in arbitrary units: Stockdale et al.[27] (—, $CH_2CN^-$; —, $CN^-$; —, mass 41); Heni and Illenberger[28] (—, $CH_2CN^-$; —, $CHCN^-$; —, $CN^-$); Sailer et al.[29] (—, $CH_2CN^-$; —, $CN^-$; —, $CHCN^-$); Li et al.[30] (—, $CH_2CN^-$; —, $CN^-$): Luxford et al.[31] (—, $CH_2CN^-$; —, $CN^-$; —, $CHCN^-$; —, $CH_3^-$). Experimental absolute EAt cross section (●)

Other related experimental data are the dissociative electron attachment (DEA) cross sections obtained from the mass/velocity analysis of anion fragments generated after the resonance formation. These species also are resonantly formed but their energy positions and relative intensities may differ from those of the corresponding EAt resonances. Once the temporary anion is formed, various competing decay pathways influence the measured anion fragment intensities, and the lifetime of the parent anion can affect the energy position identified by time of flight (TOF) spectrometers. Nonetheless, taking into account these considerations, results from different DEA experiments are shown in Figure 4 for discussion. Early experiments on negative ion formation in acetonitrile by electron impact were published by Tsuda et al.[29] and Stockdale et al.[30] in 1970 and 1974, respectively. Tsuda et al.[29] reported both positive and negative ion formation at 80, 40 and 9.5 eV. At the electron energy of 9.5 eV, which is pertinent to this study, they only observed the presence of $CN^-$ fragments. This result (not shown in Figure 4) could be compatible with the resonances we obtained at 8.8 and 9.8 eV; nonetheless, the lack of data from Ref. 29 in this energy range makes it impossible to confirm this point. Stockdale et al.[30] reported the relative intensity of the anion species detected along the energy range addressed in this section (0-20 eV). At lower energies, they detected signals for $CH_2CN^-$, $CN^-$ and mass 41 ($CH_2CN^-$ containing a $^{13}C$ atom or $CH_3CN^-$), as shown in Figure 4. These features are represented in arbitrary units but their energy positions are not always compatible with the present results, even considering their relatively poor resolution (0.5 eV). Their $CN^-$ peaks could align with the electron attachment resonances we observed at 2.8, 7.8 and 8.8 eV. However, their most intense signal corresponding to the detection of $CH_2CN^-$ is 1.2 eV above our primary resonance at 2.8 eV. Heni and Illenberger[31], in 1986, studied the negative ion formation by attachment of low-energy electrons (0-17 eV) to saturated nitriles, including $CH_3CN$. The main anion fragment was identified as $CH_2CN^-$ with an intense feature at 3.2 eV, consistent with the present results, along with a secondary peak at 8.0 eV, which also agrees with our findings. Similarly, the resonances identified as $CHCN^-$, found at 3.2 eV and 8.2 eV are also in concordance with our observations. The resonant formation of $CN^-$ was observed at 3.4 eV and primarily at 8.0 eV, both of which lie within the energy range of the resonances we are reporting here. Much weaker resonances, in the energy range of 6-14 eV, were assigned to $C_2N^-$ and $CH_3^-$ formation and are also consistent with the current results.

More recently, Sailer et al.[32] in 2003 reported low energy (0-10 eV) DEA cross sections using a TOF technique with an energy resolution of 0.14 eV, comparable to that of the current study. They analyzed several anionic fragments reporting resonances, at 2.4 and 3.9 eV, which correspond to the formation of $CN^-$ and $CH_2CN^-$, respectively. These features are compatible with the broad resonance, ranging from 2.3 to 3.9 eV, that we identified as peaking at 2.8 eV. However, regarding their cross sections they are more than three orders of magnitude lower than ours. At these energies the only open channels to decay after the electron attachment are autodetachment, with or without vibrational excitation, and anionic dissociation. This fact suggests that, within this energy range, the majority of the electron attachment events lead to autodetachment, while fewer than 0.1% lead to the formation of $CN^-$ and $CH_2CN^-$ fragments. It is important to mention that these are the first published absolute DEA cross sections, obtained by comparing the anion production yield with that of the $Cl^-$ formation by electron impact with $CCl_4$ under identical experimental conditions, which was supposed to be well established. While Sailer et al.[32] do not address the uncertainty of this calibration method, we believe it reliably indicates the order of magnitude of their reported DEA cross sections. $CN^-$ also appears at around 7.6 eV, consistent with our finding at 7.8 eV. Sailer et al.[32] also reported additional resonances of lower magnitude. The $CHCN^-$ formation was identified at 3.69 eV, located within our broad feature at 2.8 eV, and 8.6 eV, in good agreement with our resonance at 8.8 eV. Weak signals assigned to $CCN^-$ and $CH_3^-$ are likewise noted in the energy range of 6.5-9 eV. Concerning $CH_2CN^-$ formation, there is a remarkably good agreement between Sailer et al.[32] and Heni and Illenberger[31] in the position of the most prominent resonance. However, the second peak at around 8.0 eV, reported by the latter, is missing in the former. This could be due to the different sensitivity of the mass spectrometers used, TOF and quadrupole filter, respectively. Other anion fragments detected in both studies show a general good agreement, except for the position of the lower energy $CN^-$ formation peak which is shifted to lower energies, by about 1.0 eV, in the case of Sailer et al.[32]

Further DEA experiments were carried out by Li et al.[33] in 2019 using an ion imaging apparatus. This technique includes a position-sensitive detector in the TOF mass spectrometer thus providing information on the mass and velocity, and consequently the momentum, of the produced fragments. This experiment is only focused on the formation of $CH_2CN^-$, $CHCN^-$ and $CN^-$, providing only their relative intensities. Although the authors stated that they are using a “high-resolution anion velocity map imaging spectrometer” as seen from their results shown in Figure 2, the effective anion detection resolution is worse than that of the previous works, showing broad structures which clearly extend the resonance thresholds. Nonetheless the peaks of these structures are in reasonable agreement with the present results and those of Refs. 31 and 32.

In 2021, Luxford et al.[34] presented an experimental and theoretical article intended to clarify the contradictory findings reported in earlier electron attachment studies. In order to avoid systematic errors, they used three different experimental configurations with various anion spectrometers (quadrupole filter, time-of-flight and velocity map imaging) each providing distinct resolution and efficiency, yielding data on the mass of the produced anions, and their momentum distributions in the latter case. Since they do not provide absolute DEA cross section data, their main contribution to the current discussion pertains to the position and shape of the detected anionic species. The results corresponding to the main negative fragments identified by Luxford et al.[34] following DEA to $CH_3CN$ are shown in Figure 4. They observed the formation of $H^-$, $CH_2^-$, $CH_3^-$, $CN^-$, $CCN^-$, $CHCN^-$, and $CH_2CN^-$, showing that more than 90% of the anion current results from $CN^-$, $CHCN^-$, and $CH_2CN^-$ fragments, as illustrated in Figure 4. After a detailed analysis of their results, Luxford et al.[34] concluded that their reported ion yield curves are mostly consistent with the measurements of Heni and Illenberger[31] and Sailer et al.[32], despite significant discrepancies with the data of Stockdale et al.[30] and Li et al.[33], especially regarding the resonance positions. This conclusion is confirmed by the present results.

## IV. CONCLUSIONS

Total cross sections for electron scattering from acetonitrile have been measured for impact energies ranging from 1.4 to 80 eV using a magnetically confined electron transmission apparatus. Random uncertainties have been found to be within 5 % and the systematic error caused by electrons scattered in the forward direction have been evaluated by integrating the calculated differential elastic and rotational excitation cross sections over the acceptance angle of the detector. No previous TCS data have been found in the literature for comparison. Differential and integral elastic along with total scattering cross sections have been calculated, with about 10% uncertainty, for collision energies ranging from 1 to 1000 eV using our IAM-SCAR+I approach. Additional rotational excitation cross sections have been calculated within the first Born approximation to account for the strong permanent dipole moment of acetonitrile. Excluding the rotational excitations, which our experimental system cannot resolve, a good agreement within the uncertainty limits has been found between the present experimental and theoretical TCS results. With respect to elastic scattering, the existence of rotational excitations again hinders the comparison between different results. From the analysis at the differential cross section level the prevalence of rotational excitations at the lower energies and small scattering angles has been demonstrated by comparing the experimental results from Zawadzki and Khakoo[9] with the Born corrected theoretical data. This circumstance notably complicates the evaluation of the accuracy of the low energy IECS. The theoretical calculations, because they rely on the Born approximation, are consistent with each other; however, the validity of this approximation at low energies has not been confirmed, and the experimental values, which include rotational excitations, cannot be integrated for the smaller angles under 15 degrees, where they are predominant. This lack of evidence persists and would necessitate more advanced calculations and improved angular resolution in experiments for clarification.

Several resonant features on the experimental TCS have been isolated through a subtraction procedure and have been identified as electron attachment resonances. We have recognized a total of 9 resonances, with the most representative ones validated through electron transmission spectroscopy experiments.[26,27] Their corresponding absolute cross sections have been derived for the first time. The most prominent resonance has been found around 2.8 eV with a structure that reflects the nuclear motion of the temporary anion. This resonance corresponds with the shape resonance calculated through different techniques and has been assessed as a $\pi^*$ resonance[6,7,8]. Other features of less intensity have been found at 4.8, 5.4, 7.8, 8.8, 9.8, 10.5, 11.5, and 13.5 eV. The resonances in the range 4.8-9.8 eV are broadly consistent with electron transmission[26,27] and electron energy loss[28] experiments as well as with SMC and R-matrix calculations[6,7]. These features are probably mediated by $\sigma^*$ orbitals, though Feshbach or core-excited shape resonances may also be present.[7] The structures identified at higher energy from 10.5 to 13.5 eV could correspond with a broad structure noted by Maioli et al.[6] and the weak resonances attributed in Ref. 31 to the formation of $C_2N^-$.

DEA experiments provided complementary information about these electron attachment processes. Early experiments,[29-32] using quadrupole and TOF mass spectrometers revealed inconsistencies regarding the energy location and intensity of the main anion generated fragments ($CH_2CN^-$, $CHCN^-$ and $CN^-$). Recent measurements[33,34] confirmed the results from Refs. 31 and 32 that also agree with those of the present study.

The only absolute DEA cross sections available in the literature[32] are about three orders of magnitude lower than the present EAt cross sections, suggesting that for electron energies under 10 eV the majority of the electron attachment events lead to autodetachment, with merely 0.1% resulting in anionic fragmentation.

# ACKNOWLEDGMENTS

This study has been funded by the Spanish Ministerio de Ciencia e Innovación (Project PID2019-104727RB-C21). P.L.-V. acknowledges the Portuguese National Funding Agency (FCT) research grant CEFITEC (UID/00068/2025).

# AUTHOR DECLARATIONS

## Conflict of Interest

The authors have no conflicts to disclose.

## Author Contributions

A. I. Lozano: Measurements, data analysis; F. Blanco: calculations. J. C. Oller: experimental control, data acquisition and analysis; P. Limão-Vieira, experimental validation; G. García: Conceptualization, data supervision and formal analysis, writing original draft.

# DATA AVAILABILITY

The data that support the findings of this study are available within the article.